\documentclass[11pt]{article}

\usepackage[margin=1in]{geometry}
\usepackage[T1]{fontenc}
\usepackage[utf8]{inputenc}
\usepackage{lmodern}
\usepackage{microtype}
\usepackage{amsmath,amssymb,amsthm,mathtools}
\usepackage{enumitem}
\usepackage{xcolor}
\usepackage{tikz}
\usetikzlibrary{backgrounds,arrows.meta,positioning,calc}
\usepackage[colorlinks=true,linkcolor=blue!60!black,citecolor=green!40!black,urlcolor=blue!60!black]{hyperref}
\usepackage[ruled,vlined,linesnumbered]{algorithm2e}
\usepackage[capitalize,nameinlink,noabbrev]{cleveref}
\usepackage{bbm}

\theoremstyle{plain}
\newtheorem{theorem}{Theorem}[section]
\newtheorem{lemma}[theorem]{Lemma}
\newtheorem{claim}[theorem]{Claim}

\newtheorem{fact}[theorem]{Fact}
\theoremstyle{definition}
\newtheorem*{threesum}{Integer 3SUM}

\crefname{fact}{Fact}{Facts}
\crefname{algocf}{Algorithm}{Algorithms}
\Crefname{algocf}{Algorithm}{Algorithms}

\setlist[itemize]{leftmargin=1.5em,itemsep=0.2ex,topsep=0.4ex}
\setlist[enumerate]{leftmargin=1.8em,itemsep=0.2ex,topsep=0.4ex}

\SetKwInOut{Input}{Input}
\SetKwInOut{Output}{Output}

\newcommand{\Z}{\mathbb{Z}}
\newcommand{\E}{\mathbb{E}}
\newcommand{\cX}{\mathcal{X}}
\newcommand{\cY}{\mathcal{Y}}
\newcommand{\cZ}{\mathcal{Z}}

\newcommand{\bl}{\boldsymbol{\lambda}}
\newcommand{\wt}{\operatorname{wt}}
\newcommand{\polylog}{\operatorname{polylog}}

\newcommand{\Certify}{\textsc{Certify}}

\newcommand{\cB}{\mathcal{B}}
\newcommand{\cC}{\mathcal{C}}
\newcommand{\cD}{\mathcal{D}}

\title{3SUM in $O(n^{1.921})$ Time via Selected-Entries Subset Convolution}
\author{Amir Carmel}
\date{}

\begin{document}
\maketitle

\begin{abstract}
Alman and Vassilevska Williams (arXiv, 2026) recently presented the first truly subquadratic algorithm for (integer) 3SUM. Their key technique is a fast algorithm for selected entries of rectangular matrix products. Chan, Itakura, Ma and Yu (arXiv, 2026) gave another algorithm, which replaces this subroutine by selected entries of a subset convolution and runs in randomized $O(n^{1.965})$ time. 
We first give a simplified presentation and analysis of the algorithm of Chan et al. We then build on it to obtain a randomized algorithm that runs in $O(n^{1.921})$ time.

Both algorithms consist of independent trials. In each trial, the numbers are hashed to residues modulo a prime, the residues are represented by sets, and selected entries of a subset convolution are computed. Chan et al.\ represent each residue by a single set, given by its binary representation. Then the ground set has one element per bit of the hashed numbers, and a trial detects a fixed solution only with polynomially small probability. We instead assign random weights to the elements of the ground set, and represent each residue by all sets of a fixed size whose total weight equals it. 
Then the ground set can be larger than the number of bits, and a trial detects a fixed solution with constant probability.
\end{abstract}
\section{Introduction}\label{sec:intro}

The 3SUM problem is one of the central problems in fine-grained complexity. In its integer version, we are given sets $A$, $B$ and $C$ of at most $n$ integers each, of absolute value at most $n^{O(1)}$, and the goal is to decide whether there exist $a\in A$, $b\in B$ and $c\in C$ such that $a+b=c$. Simple algorithms solve the problem in $O(n^2)$ time, and until recently all known algorithms saved only polylogarithmic factors over this bound~\cite{BDP08,GP18,Cha20}. It was conjectured that no algorithm runs in $O(n^{2-\varepsilon})$ time for a constant $\varepsilon>0$, and reductions from 3SUM turned this conjecture into conditional lower bounds for a wide range of problems~\cite{GO95,Vas18}. Alman and Vassilevska Williams~\cite{AW26} recently presented the first truly subquadratic algorithm for integer 3SUM, together with the first truly subcubic algorithm for all-pairs shortest paths (APSP), thereby refuting the 3SUM conjecture.\footnote{The algorithm was found by an internal research model at Anthropic and shared with the authors.}

The algorithm in~\cite{AW26} reduces 3SUM to computing selected entries of a rectangular matrix product faster than the full product. They obtain such an algorithm by modifying the matrix multiplication techniques of Sch\"onhage~\cite{Sch81} and Coppersmith~\cite{Cop82} so that they exploit the sparsity of the requested output, and solve 3SUM deterministically in $O(n^{1.9992})$ time. Karingula and Lovett~\cite{KL26} gave a simplified proof of this subroutine, with weaker exponents. 
Chan, Itakura, Ma and Yu~\cite{CIMY26} then showed that for 3SUM, matrix multiplication can be avoided altogether. 
They reduce the problem to computing selected entries of a \emph{subset convolution}, and obtain a randomized algorithm that runs in $O(n^{1.965})$ time (the exponent was not their focus).\footnote{As of December 7, 2026, a Lean-verified algorithm with running time $O(n^{1.920279409})$ is listed at \url{https://bigospeedrun.com/3sum}, without an accompanying manuscript.} With a similar approach, they also refuted the $k$-SUM hypothesis for integer inputs and every odd $k$.

In this paper, we simplify the approach of Chan et al.\ and push it further.

\begin{theorem}\label{thm:main}
There is a randomized algorithm that solves integer 3SUM in $O(n^{1.921})$ time.
\end{theorem}
\subsection{Technical overview}\label{sec:overview}

There are two simple ways to decide, for every $c\in C$, whether $c\in A+B$. The first stores $A+B$ in a hash table in $O(n^2)$ time and space, and then answers each $c\in C$ in constant time. The second is the classical two-pointer algorithm, which sorts $A$ and $B$ and then answers each $c\in C$ in $O(n)$ time. Both take $O(n^2)$ time in total. 
To improve on both, the idea is to interpolate between the two: preprocess $A$ and $B$ in sub-quadratic time, and then answer each $c\in C$ in sub-linear time. To obtain this, the algorithm of Chan et al.~\cite{CIMY26} computes \emph{selected entries} of a subset convolution, which we now describe.

For functions $f$ and $g$ on the subsets of a ground set $[m]=\{0,\dots,m-1\}$, the \emph{subset convolution} is
\[
  (f\star g)(Z)=\sum_{X\sqcup Y=Z}f(X)\,g(Y),
\]
where $X\sqcup Y=Z$ means that $X$ and $Y$ are disjoint and $X\cup Y=Z$. We use its ranked version, in which the supports of $f$ and $g$ consist of sets of size $t$, and the queried sets have size $2t$. Since $|X|=|Y|=t$ and $|Z|=2t$, the condition $X\cup Y=Z$ already forces $X\cap Y=\emptyset$, and inclusion--exclusion gives, for every $Z$ with $|Z|=2t$,
\begin{equation}\label{eq:ie-overview}
  (f\star g)(Z)=\sum_{S\subseteq Z}(-1)^{|Z\setminus S|}\,\hat f(S)\,\hat g(S),
  \qquad\text{where}\quad \hat f(S)=\sum_{X\subseteq S}f(X).
\end{equation}
The function $\hat f$ is the \emph{zeta transform} of $f$, and~\eqref{eq:ie-overview} expresses $f\star g$ as the inverse zeta (M\"obius) transform of the pointwise product $\hat f\hat g$.
Both are computed by the same dynamic program over the elements of $[m]$. For a function $\varphi$ on the subsets of $[m]$ and a sign $w\in\{+1,-1\}$, let $\varphi^{(m)}=\varphi$, and for $i=m-1,\dots,0$ let
\begin{equation}\label{eq:dp-overview}
  \varphi^{(i)}(S)=\varphi^{(i+1)}(S)+w\cdot\mathbbm{1}_{\{i\in S\}}\cdot\varphi^{(i+1)}(S\setminus\{i\}).
\end{equation}
Then $\varphi^{(0)}(S)=\sum_{X\subseteq S}w^{|S\setminus X|}\varphi(X)$. With $w=+1$ and $\varphi=f$, this yields $\hat f$; with $w=-1$ and $\varphi=\hat f\hat g$, it yields the M\"obius transform of $\hat f\hat g$, which by~\eqref{eq:ie-overview} equals $f\star g$ on sets of size $2t$. This is Yates's algorithm~\cite{Yates37}; see also~\cite{BHKK07,BHK09,DBLP:conf/sosa/BrandCLP26}.

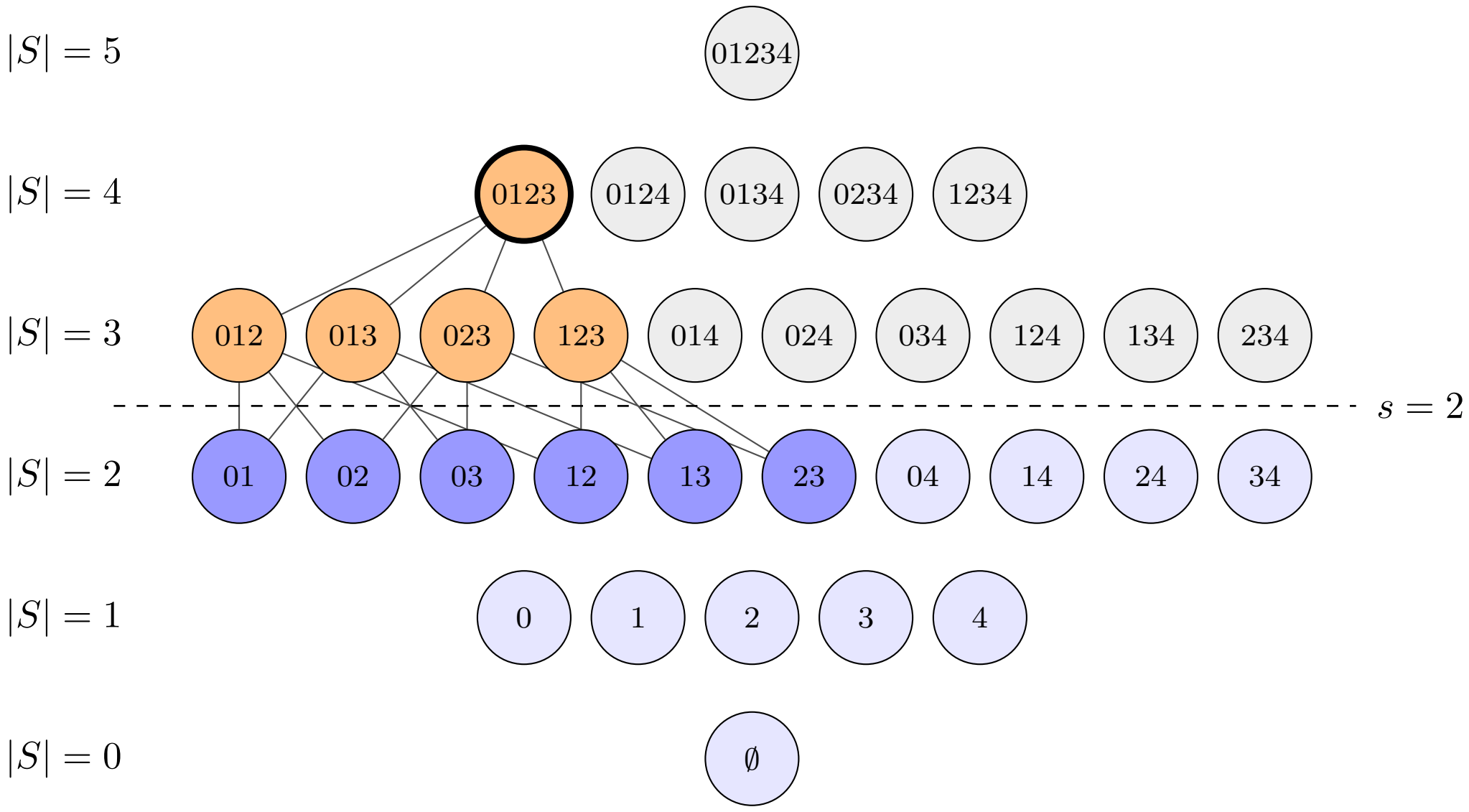
\begin{figure}[t]
\centering
\begin{tikzpicture}[
  x=10.5mm, y=13mm,
  every node/.style={text=black},
  set/.style={circle, draw=black, line width=0.4pt, minimum size=8.6mm,
              inner sep=0pt, font=\scriptsize},
  shared/.style={set, fill=blue!10},
  read/.style={set, fill=blue!40},
  query/.style={set, fill=orange!50},
  unused/.style={set, fill=black!7},
]
\def\lrow#1#2#3{%
  \foreach \lab/\sty [count=\i from 0] in {#3} {%
    \node[\sty] (S\lab) at ({\i-(#2-1)/2}, #1) {\lab};
  }%
}
\node[shared] (Sempty) at (0,0) {$\emptyset$};
\lrow{1}{5}{0/shared,1/shared,2/shared,3/shared,4/shared}
\lrow{2}{10}{01/read,02/read,03/read,12/read,13/read,23/read,04/shared,14/shared,24/shared,34/shared}
\lrow{3}{10}{012/query,013/query,023/query,123/query,014/unused,024/unused,034/unused,124/unused,134/unused,234/unused}
\lrow{4}{5}{0123/query,0124/unused,0134/unused,0234/unused,1234/unused}
\node[unused] (S01234) at (0,5) {01234};
\draw[line width=1.5pt] (S0123) circle (4.3mm);
\begin{scope}[on background layer]
  \foreach \u/\v in {0123/012,0123/013,0123/023,0123/123,
                     012/01,012/02,012/12,013/01,013/03,013/13,
                     023/02,023/03,023/23,123/12,123/13,123/23}
    \draw[black!70, line width=0.4pt] (S\u) -- (S\v);
\end{scope}
\draw[dashed, line width=0.5pt] (-5.6,2.5) -- (5.3,2.5);
\node[anchor=west, font=\small] at (5.35,2.5) {$s=2$};
\foreach \k in {0,...,5}
  \node[anchor=east, font=\small] at (-5.4,\k) {$|S|=\k$};
\end{tikzpicture}
\caption{The subset lattice of $\{0,\dots,4\}$, with the queried set $Z=\{0,1,2,3\}$ (thick circle) and the cutoff $s=2$. Each set is labeled by its elements, and level $j$ consists of the sets of size $j$. The blue sets, at levels at most $s$, are computed once and shared by all queries; the dark blue ones are read by this query. The orange sets are the subsets of $Z$ above level $s$, which are computed for this query. 
}
\label{fig:lattice}
\end{figure}

We view the subsets of $[m]$, ordered by inclusion, as a lattice, whose level $j$ consists of the sets of size $j$. Hence in \eqref{eq:dp-overview} the value at $S$ depends only on the subsets of $S$, and a single entry can be computed without computing the entire table. Fix a cutoff $s$ with $t\le s<2t$. In a preprocessing phase, we run the dynamic program on all sets at levels at most $s$, and store all intermediate values. For each queried set $Z$, we then run it only on the subsets of $Z$ above level $s$, and read the stored values whenever a step reaches level $s$; see \cref{fig:lattice}. If $f$ and $g$ have at most $n$ nonzero values and $\mathcal Q$ is the family of queried sets, the total time is
\[
  O\Big(\Big(n+\binom{m}{\le s}+|\mathcal Q|\binom{2t}{>s}\Big)\cdot m^2\Big),
\]
where $\binom{m}{\le s}$ is the number of sets at levels at most $s$, and $\binom{2t}{>s}$ is the number of subsets of $Z$ above level $s$.

We now show how subset convolution can be used to speed up 3SUM. For a nonnegative integer $x$, let $\pi(x)$ be the set of positions of the ones in the binary representation of $x$, and let $\wt(x)=|\pi(x)|$. If $\pi(x)\cap\pi(y)=\emptyset$, then $\pi(x+y)=\pi(x)\sqcup\pi(y)$, and $\wt(x+y)=\wt(x)+\wt(y)$. Suppose that every element of $A$ and $B$ has exactly $t$ ones and every element of $C$ has exactly $2t$ ones. Then $a+b=c$ holds if and only if $\pi(c)=\pi(a)\sqcup\pi(b)$. Hence the ranked subset convolution of the indicator functions of $\{\pi(a):a\in A\}$ and $\{\pi(b):b\in B\}$, evaluated at $\pi(c)$, is the number of pairs $(a,b)\in A\times B$ with $a+b=c$.

The next challenge is to find such a suitable representation.
Draw a random prime $p\in(2^d,2^{d+1}]$, where $d$ is fixed later, a uniform $\xi\in[p]\setminus\{0\}$ and uniform $\alpha,\beta\in[p]$, and let
\[
  h_A(a)=(\xi a+\alpha)\bmod p,\qquad
  h_B(b)=(\xi b+\beta)\bmod p,\qquad
  h_C(c)=(\xi c+\alpha+\beta)\bmod p.
\]
We have $h_A(a)+h_B(b)\equiv h_C(a+b)\pmod p$. Keep $a\in A$ only if $h_A(a)<2^d$ and $\wt(h_A(a))=t$, keep $b\in B$ only if $h_B(b)<2^d$ and $\wt(h_B(b))=t$, and keep $c\in C$ only if $h_C(c)<2^d$ and $\wt(h_C(c))=2t$. Then compute the ranked subset convolution on the ground set $[d]$, with the sets $\pi(h_A(a))$ and $\pi(h_B(b))$ of the kept elements of $A$ and $B$, at the queried sets $\pi(h_C(c))$ of the kept elements of $C$. If $a+b=c$ and $\pi(h_A(a))\cap\pi(h_B(b))=\emptyset$, then $h_A(a)+h_B(b)<2^d<p$, so $h_A(a)+h_B(b)=h_C(c)$, and the pair $(a,b)$ is counted at $\pi(h_C(c))$. The pair $(h_A(a),h_B(b))$ is uniform in $[p]^2$, so this happens with probability $\binom{d}{2t}\binom{2t}{t}/p^2$, which is the fraction of pairs in $[p]^2$ whose two entries are below $2^d$, have $t$ ones each, and have disjoint sets of ones; we call such pairs \emph{valid}. This probability is small, so the algorithm repeats this procedure many times with independent randomness. We call each repetition a \emph{trial}.

A positive count at the queried set of $c$ does not prove that $c\in A+B$, because a \emph{false-positive pair} $(a',b')$, with $a'+b'\equiv c\pmod p$ but $a'+b'\neq c$, may be counted there too. To certify the count, compute $\tau(c)=\sum(a'+b'-c)^2$, where the sum is over the counted pairs. Observe that this quantity can also be computed with subset convolutions, by giving the set of $a$ the weight $a^u$ and the set of $b$ the weight $b^v$, for $u+v\le2$. If the count is positive and $\tau(c)=0$, then every counted pair is a solution.

Hence a trial certifies $c$ if the solution is counted at the queried set $Z=\pi(h_C(c))$ and no false-positive pair is counted there. This determines how large $p$ must be. A false-positive pair $(a',b')$ is counted at $Z$ only if $a'+b'\equiv c\pmod p$, which holds for about $n^2/p$ pairs, and only if $\pi(h_A(a'))$ is one of the $\binom{2t}{t}$ subsets of $Z$ of size $t$, which happens with probability about $\binom{2t}{t}/p$ and determines $h_B(b')$. So the expected number of false-positive pairs counted at $Z$ is about $n^2\binom{2t}{t}/p^2$, and $p^2\approx n^2\binom{2t}{t}$ suffices. 

With this choice, a trial certifies a fixed $c\in A+B$ with probability about $\binom{d}{2t}\binom{2t}{t}/p^2\approx\binom{d}{2t}/n^2$, so about $n^2/\binom{d}{2t}$ trials suffice, each with its own table. An element $c$ is queried in a trial only if $h_C(c)<2^d$ and $\wt(h_C(c))=2t$, which happens with probability about $\binom{d}{2t}/p$. So each $c$ is queried about $n^2/p\approx n/2^t$ times over all trials. Up to polylogarithmic factors, the total time is therefore
\[
  \frac{n^2}{\binom{d}{2t}}\cdot\binom{d}{\le s}+n\cdot\frac{n}{2^t}\cdot\binom{2t}{>s}.
\]
Choosing $t\approx0.2\log n$, so that $d\approx\log n+t\approx1.2\log n$, and $s\approx2t-0.033\log n$ balances the two terms, and gives $O(n^{1.965})$ time. We present this algorithm in \cref{sec:cimy} with one change: every trial draws a fresh prime. The trials are then independent, and two elements of the same set that collide modulo $p$ only cost a small loss in a single trial. This removes two parts of~\cite{CIMY26}: the conditioning on a good prime in the analysis, and the preprocessing step that handles colliding elements separately. What remains is a sequence of independent trials, each of which hashes the input and calls the certification procedure once. The running time does not change, and \cref{sec:improved} follows the same structure.

\begin{figure}[t]
\centering
\begin{tikzpicture}[
  every node/.style={text=black, font=\small},
  box/.style={draw=black, line width=0.4pt, rounded corners=1.5pt, align=center,
              inner sep=3pt, minimum height=12mm},
  hash/.style={box, fill=black!7, text width=28mm},
  rep/.style={box, fill=blue!10, text width=28mm},
  fam/.style={box, fill=blue!40, text width=24mm},
  cert/.style={box, fill=orange!50, text width=33mm, minimum height=42mm},
  arr/.style={-{Stealth[length=2mm]}, line width=0.5pt},
  lab/.style={font=\footnotesize\itshape, anchor=south west, inner sep=0pt},
]
\node (a1) at (0,0) {$a$};
\node[hash, right=4mm of a1] (h1) {$h_A(a)={}$\\ $(\xi a+\alpha)\bmod p$};
\node[rep,  right=4mm of h1] (r1) {binary digits:\\ $\pi(h_A(a))$, if it\\ has $t$ ones};
\node[fam,  right=4mm of r1] (f1) {$\cX(a)$ contains\\ at most one set\\ in $\binom{[d]}{t}$};
\node (a2) at (0,-3) {$a$};
\node[hash] (h2) at (h1 |- a2) {$(a+\alpha_j)\bmod p_j$\\ for $j=0,1$};
\node[rep]  (r2) at (r1 |- a2) {all $X=(x_0,x_1)$ with\\ $\bl_j(x_j)\equiv a+\alpha_j$};
\node[fam]  (f2) at (f1 |- a2) {$\cX(a)$ contains\\ many sets\\ in $\binom{[L]}{t}^2$};
\node[lab] at ([yshift=2.5mm]a1.west |- h1.north) {binary representation (\cref{sec:cimy}): ground set $[d]$, tied to $p\in(2^d,2^{d+1}]$};
\node[lab] at ([yshift=2.5mm]a2.west |- h2.north) {random weights (\cref{sec:improved}): ground set $[2L]$, viewed as two copies of $[L]$};
\node[cert, right=6mm of $(f1.east)!0.5!(f2.east)$] (c)
  {$\Certify(\cX,\cY,\cZ,s)$:\\[2pt] selected entries of a subset convolution and the certificate\\[2pt] (\cref{sec:conv})};
\foreach \u/\v in {a1/h1,h1/r1,r1/f1,a2/h2,h2/r2,r2/f2} {\draw[arr] (\u) -- (\v);}
\draw[arr] (f1.east) -- (c.west |- f1.east);
\draw[arr] (f2.east) -- (c.west |- f2.east);
\end{tikzpicture}
\caption{Comparison of the set representations in the two algorithms. Both algorithms are then based on selected entries of a subset convolution and the certificate of \cref{sec:conv}. The parameter $s$ is the cutoff and is chosen differently in the two algorithms.}
\label{fig:pipeline}
\end{figure}
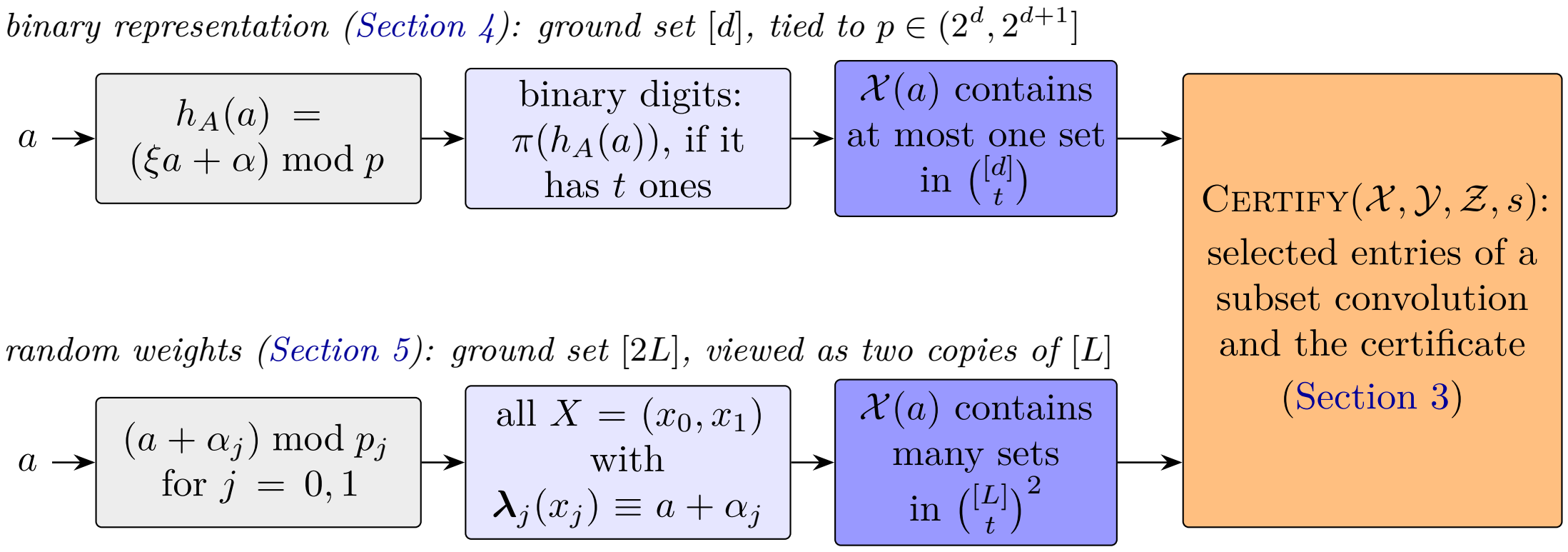

We then describe our algorithm in Section~\ref{sec:improved}, which obtains an improved running time by using a different representation. We compare the two representations in \Cref{fig:pipeline}.
The binary representation of~\cite{CIMY26} is one-to-one: each value below $2^d$ corresponds to a single set. This has two consequences. First, a solution is counted only in the trials in which its two hash values happen to have $t$ ones each and disjoint sets of ones. Second, the size of the ground set is tied to the modulus, $d\approx\log p$.

To improve on both, we give the elements of a ground set $[L]$ independent uniform weights $\bl=(\lambda_0,\dots,\lambda_{L-1})\in\Z_p^L$, and define the weight of a set $X\subseteq[L]$ as $\bl(X)=\sum_{i\in X}\lambda_i\bmod p$. As for binary representations, $\bl(X\sqcup Y)\equiv\bl(X)+\bl(Y)\pmod p$; in fact, the binary representation corresponds to the weights $\lambda_i=2^i$ over the integers, since $x=\sum_{i\in\pi(x)}2^i$. Now every residue is the weight of many sets. Let $\alpha,\beta\in\Z_p$ be random shifts. We represent $a$ by \emph{all} $t$-sets $X$ with $\bl(X)\equiv a+\alpha\pmod p$, represent $b$ by all $t$-sets $Y$ with $\bl(Y)\equiv b+\beta\pmod p$, and let the queried sets of $c$ be all $2t$-sets $Z$ with $\bl(Z)\equiv c+\alpha+\beta\pmod p$. If $X$ represents $a$, $Y$ represents $b$ and $X\cap Y=\emptyset$, then $X\sqcup Y$ is a queried set of $a+b$.

Similarly, call an ordered pair $(X,Y)$ of disjoint $t$-subsets of $[L]$ a \emph{valid pair}; there are $\binom{L}{2t}\binom{2t}{t}$ valid pairs. Fix a solution $a+b=c$. Every valid pair $(X,Y)$ with $\bl(X)\equiv a+\alpha$ and $\bl(Y)\equiv b+\beta\pmod p$ causes $(a,b)$ to be counted at the queried set $X\sqcup Y$ of $c$. The pair $(a+\alpha,b+\beta)$ is uniform in $\Z_p^2$ and independent of $\bl$, so if there are at least $p^2$ valid pairs, then the expected number of such valid pairs is at least $1$. We show that at least one such valid pair exists with probability at least $4/17$ (\cref{lem:cover}). Hence, with this representation, a solution is counted with constant probability in every trial, compared with about $\binom{d}{2t}/n^2\approx n^{-0.9}$ for the binary representation.

It remains to ensure that no false-positive pair is counted at the same queried set. A false-positive pair $(a',b')$ is counted at a queried set $Z$ of $c$ only if $a'+b'\equiv c\pmod p$, and only if one of the $\binom{2t}{t}$ splits of $Z$ into two $t$-sets has the right weights. As in the binary case, the expected number of false-positive pairs counted at $Z$ is about $n^2\binom{2t}{t}/p^2$. Since $p^2$ is about the number of valid pairs, this is about $n^2/\binom{L}{2t}$, so we need at least about $n^2$ sets of size $2t$, which is too many.

To avoid this, we split the ground set into two copies, each with its own prime, shifts and weights, and require the representation to hold in both copies. A false-positive pair must now pass the test above in both copies independently, so the expected number of false-positive pairs counted at a queried set is about $n^2/\binom{L}{2t}^2$, and each copy needs only about $n$ sets of size $2t$. Grouping them by weight takes about $n$ time per copy, and the queried sets of $c$ are the pairs formed by one weight class of each copy.

Since the size of the ground set is no longer tied to the modulus, we have more freedom in choosing the parameters, and balancing the cost of the table against the cost of the queries gives $O(n^{1.921})$ time.

\paragraph{Roadmap.}
We set the preliminaries in \Cref{sec:prelim}. \Cref{sec:conv} presents the mechanism shared by both algorithms: selected entries of a subset convolution, and the certification. \Cref{sec:cimy} presents the algorithm of Chan et al.\ with a simplified analysis, which runs in $O(n^{1.965})$ time. \Cref{sec:improved} presents the many-to-one representation and proves \cref{thm:main}.

\section{Preliminaries}\label{sec:prelim}

For a set $S$, $\binom{S}{t}$ is the family of $t$-subsets of $S$. For integers $m$ and $t$, we write $\binom{m}{\le t}=\sum_{j\le t}\binom mj$, and define $\binom{m}{\ge t}$ and $\binom{m}{>t}$ similarly. For sets $X$, $Y$ and $Z$, we write $X\sqcup Y=Z$ if $X\cap Y=\emptyset$ and $X\cup Y=Z$. For a nonnegative integer $x$, $\pi(x)$ is the set of positions of the ones in the binary representation of $x$, and $\wt(x)=|\pi(x)|$.

The algorithms we describe run in expected time and succeed with constant probability. The high-probability guarantee of \cref{thm:main} then follows by a simple amplification argument. 

\begin{threesum}
Given sets $A,B,C\subseteq[U]$ of at most $n$ integers each, where $U=n^{O(1)}$, decide whether there are $a\in A$, $b\in B$ and $c\in C$ with $a+b=c$.
\end{threesum}

Let $H(x)=-x\log x-(1-x)\log(1-x)$ be the binary entropy function.

\begin{fact}[Entropy bounds for binomial coefficients]\label{fact:entropy}
For integers $0\le k\le m$, we have $\binom{m}{k}\ge2^{mH(k/m)}/(m+1)$, and if $k\le m/2$, then $\binom{m}{\le k}\le2^{mH(k/m)}$. Moreover, $\binom{2t}{t}\ge4^t/(2\sqrt t)$ for every integer $t\ge1$.
\end{fact}

We also use the following standard fact about reducing integers modulo a  random prime.

\begin{fact}\label{fact:primes}
There is an absolute constant $c_0\ge1$ with the following property. Let $P,U\ge2$, and let $p$ be a uniformly random prime in $(P,2P]$. Then every nonzero integer $z$ with $|z|<2U$ is divisible by $p$ with probability at most $\eta = c_0\log U/P$. Moreover, such a prime $p$ can be sampled in expected $\polylog P$ time.
\end{fact}

\section{Selected Entries of Subset Convolutions}\label{sec:conv}
\subsection{Subset convolution}\label{sec:subset-conv}

Throughout this section, $m$ and $t$ are positive integers with $2t\le m$. For functions $f,g\colon2^{[m]}\to\Z$, the \emph{subset convolution} of $f$ and $g$ is the function $f\star g\colon2^{[m]}\to\Z$ given by
\[
  (f\star g)(Z)=\sum_{(X,Y):\ X\sqcup Y=Z}f(X)\,g(Y),
\]
where the sum is over ordered pairs. The \emph{zeta transform} and the \emph{M\"obius transform} of a function $\varphi\colon2^{[m]}\to\Z$ are given by
\[
  \hat\varphi(S)=\sum_{X\subseteq S}\varphi(X)
  \qquad\text{and}\qquad
  \check\varphi(S)=\sum_{X\subseteq S}(-1)^{|S\setminus X|}\varphi(X).
\]
When $f$ and $g$ vanish outside $\binom{[m]}{t}$, the subset convolution at sets of size $2t$ is the M\"obius transform of the pointwise product $\hat f\,\hat g$~\cite{BHKK07}. That is, for every $Z\in\binom{[m]}{2t}$,
\begin{equation}\label{eq:ie}
  (f\star g)(Z)=\sum_{S\subseteq Z}(-1)^{|Z\setminus S|}\,\hat f(S)\,\hat g(S).
\end{equation}
To see this, expand the right-hand side as
\[
  \sum_{S\subseteq Z}(-1)^{|Z\setminus S|}\sum_{X,Y\subseteq S}f(X)\,g(Y)
  =\sum_{X,Y\subseteq Z}f(X)\,g(Y)\sum_{S:\ X\cup Y\subseteq S\subseteq Z}(-1)^{|Z\setminus S|}.
\]
The inner sum equals $(1-1)^{|Z\setminus(X\cup Y)|}$, which is $1$ if $X\cup Y=Z$ and $0$ otherwise. If $f(X)\,g(Y)\neq0$, then $|X|+|Y|=2t=|Z|$, so $X\cup Y=Z$ holds exactly when $X\sqcup Y=Z$.

Both transforms are computed by Yates's algorithm~\cite{Yates37} (see also~\cite{BHKK07,BHK09,DBLP:conf/sosa/BrandCLP26}), a dynamic program that handles one element of $[m]$ at a time. For $\varphi\colon2^{[m]}\to\Z$, let $\hat\varphi^{(m)}=\check\varphi^{(m)}=\varphi$, and for $i=m-1,\dots,0$ let
\begin{equation}\label{eq:yates}
  \hat\varphi^{(i)}(S)=\hat\varphi^{(i+1)}(S)+\mathbbm{1}_{\{i\in S\}}\cdot\hat\varphi^{(i+1)}(S\setminus\{i\}),
  \qquad
  \check\varphi^{(i)}(S)=\check\varphi^{(i+1)}(S)-\mathbbm{1}_{\{i\in S\}}\cdot\check\varphi^{(i+1)}(S\setminus\{i\}),
\end{equation}
By induction on $m-i$,
\[
  \hat\varphi^{(i)}(S)=\sum_{X\subseteq S:\ X\cap[i]=S\cap[i]}\varphi(X)
  \qquad\text{and}\qquad
  \check\varphi^{(i)}(S)=\sum_{X\subseteq S:\ X\cap[i]=S\cap[i]}(-1)^{|S\setminus X|}\varphi(X),
\]
so $\hat\varphi^{(0)}=\hat\varphi$ and $\check\varphi^{(0)}=\check\varphi$. Each step computes the value at $S$ from the previous values at $S$ and at $S\setminus\{i\}$. Consequently, for every $s$, the values at the sets of size at most $s$ can be computed from values at such sets only, and the value at a set $S$ depends only on the values of $\varphi$ at subsets of $S$.

The following theorem uses this to compute selected entries of a ranked subset convolution: it runs the dynamic program up to a cutoff size $s$ in a preprocessing phase, and continues it inside each queried set; see \cref{fig:lattice}.

\begin{theorem}[\cite{BHKK10,CIMY26}]\label{thm:selected}
Let $t\le s<2t$, and let $f,g\colon2^{[m]}\to\Z$ be supported on $\binom{[m]}{t}$, with at most $n_0$ nonzero values in total. Then, in the word RAM model with words of $\Theta(m)$ bits, after a preprocessing phase that takes $O\big(m^2(n_0+\binom{m}{\le s})\big)$ time, the value $(f\star g)(Z)$ can be computed for any given $Z\in\binom{[m]}{2t}$ in $O\big(m^2\binom{2t}{>s}\big)$ time.
\end{theorem}

\subsection{Certification}\label{sec:certify}

In both algorithms (Section~\ref{sec:cimy} and~\ref{sec:improved}), each $a\in A$ and each $b\in B$ are represented by families $\cX(a)\subseteq\binom{[m]}{t}$ and $\cY(b)\subseteq\binom{[m]}{t}$, respectively, and each $c\in C$ by a family $\cZ(c)\subseteq\binom{[m]}{2t}$. For $Z\in\binom{[m]}{2t}$, a \emph{representation at $Z$} is a tuple $(a,X,b,Y)$ with $a\in A$, $X\in\cX(a)$, $b\in B$, $Y\in\cY(b)$ and $X\sqcup Y=Z$. Let $\sigma(Z)$ be the number of representations at $Z$, and for $c\in C$ let
\[
  \tau_c(Z)=\sum(a+b-c)^2,
\]
where the sum is over the representations $(a,X,b,Y)$ at $Z$. As in~\cite{CIMY26, CKK26}, if $\sigma(Z)>0$ and $\tau_c(Z)=0$, then there is at least one representation at $Z$, and every representation at $Z$ has $a+b=c$, so $c\in A+B$.

Both quantities are selected entries of subset convolutions. For $u\in\{0,1,2\}$, let
\[
  f_u(X)=\sum_{a\in A:\ X\in\cX(a)}a^u
  \qquad\text{and}\qquad
  g_u(Y)=\sum_{b\in B:\ Y\in\cY(b)}b^u .
\]
Then $(f_u\star g_v)(Z)$ is the sum of $a^ub^v$ over the representations $(a,X,b,Y)$ at $Z$. Hence $\sigma(Z)=(f_0\star g_0)(Z)$, and expanding $(a+b-c)^2=a^2+2ab+b^2-2ca-2cb+c^2$ gives
\begin{equation}\label{eq:tau}
  \tau_c(Z)=\big(f_2\star g_0+2\,f_1\star g_1+f_0\star g_2\big)(Z)-2c\,\big(f_1\star g_0+f_0\star g_1\big)(Z)+c^2\,(f_0\star g_0)(Z).
\end{equation}

Given the families and a cutoff $s$ with $t\le s<2t$, the procedure $\Certify(\cX,\cY,\cZ,s)$ computes the functions $f_u$ and $g_u$, in $O(mn_0)$ time, where $n_0=\sum_{a\in A}|\cX(a)|+\sum_{b\in B}|\cY(b)|$, and runs the preprocessing phase of \cref{thm:selected} for each of the six pairs $(f_u,g_v)$ with $u+v\le2$. Then, for every $c\in C$ and every $Z\in\cZ(c)$, it computes $\sigma(Z)$ and $\tau_c(Z)$ by~\eqref{eq:tau}, using the query phase of \cref{thm:selected}, and it outputs $c$ if $\sigma(Z)>0$ and $\tau_c(Z)=0$. Each pair $(f_u,g_v)$ is supported on $\binom{[m]}{t}$ and has at most $n_0$ nonzero values in total, of absolute value at most $nU^2=n^{O(1)}$. Hence, \cref{thm:selected} yields the following.

\begin{claim}\label{clm:certify}
Let $m=\Theta(\log n)$ and $t\le s<2t$. Then the following hold.
\begin{enumerate}[label=(\roman*)]
\item Every element that $\Certify$ outputs lies in $A+B$.
\item If, for some $Z\in\cZ(c)$, there is at least one representation at $Z$, and every representation $(a,X,b,Y)$ at $Z$ has $a+b=c$, then $\Certify$ outputs $c$.
\item $\Certify$ runs in $O\big(m^2(n_0+\binom{m}{\le s})+m^2\binom{2t}{>s}\sum_{c\in C}|\cZ(c)|\big)$ time.
\end{enumerate}
\end{claim}

\section{The Algorithm of Chan, Itakura, Ma and Yu}\label{sec:cimy}

In this section we present the algorithm of Chan, Itakura, Ma and Yu~\cite{CIMY26}, with one change: every trial draws its own random prime, instead of sharing one prime across all trials. This makes the trials independent, which then allows us to significantly simplify the analysis. The proof of \cref{lem:binary-trial} also serves as the template for the analysis in \cref{sec:improved}. We prove the following theorem.

\begin{theorem}[\cite{CIMY26}]\label{thm:cimy}
There is a randomized algorithm that solves integer 3SUM in $O(n^{1.965})$ time.
\end{theorem}

Let $d$, $t$ and $s$ be integers with $t\le s<2t\le d$, to be fixed later. A pair $(x,y)$ of integers in $[2^d]$ is \emph{valid} if $\wt(x)=\wt(y)=t$ and $\pi(x)\cap\pi(y)=\emptyset$. A valid pair is determined by the set $\pi(x)\sqcup\pi(y)\in\binom{[d]}{2t}$ and by the split of this set into two $t$-sets, so there are $\binom{d}{2t}\binom{2t}{t}$ valid pairs. If $(x,y)$ is valid, then $\pi(x+y)=\pi(x)\sqcup\pi(y)$, and in particular $x+y<2^d$.

The algorithm runs
\[
  \mu=\bigg\lceil\frac{8\cdot4^d}{\binom{d}{2t}\binom{2t}{t}}\bigg\rceil
\]
independent trials of \cref{alg:binary-trial}, and reports that $c\in A+B$ for every $c\in C$ that is output by some trial. Here $\Certify$ is applied with the ground set $[d]$, that is, with $m=d$.

\begin{algorithm}[H]
\caption{$\textsc{BinaryTrial}(A,B,C)$}\label{alg:binary-trial}
draw a uniformly random prime $p\in(2^d,2^{d+1}]$, a uniform $\xi\in[p]\setminus\{0\}$, and uniform $\alpha,\beta\in[p]$\;
let $h_A(a)=(\xi a+\alpha)\bmod p$, $h_B(b)=(\xi b+\beta)\bmod p$ and $h_C(c)=(\xi c+\alpha+\beta)\bmod p$\;
\For{$a\in A$}{
  $\cX(a)\gets\{\pi(h_A(a))\}$ if $h_A(a)<2^d$ and $\wt(h_A(a))=t$, and $\cX(a)\gets\emptyset$ otherwise\;
}
\For{$b\in B$}{
  $\cY(b)\gets\{\pi(h_B(b))\}$ if $h_B(b)<2^d$ and $\wt(h_B(b))=t$, and $\cY(b)\gets\emptyset$ otherwise\;
}
\For{$c\in C$}{
  $\cZ(c)\gets\{\pi(h_C(c))\}$ if $h_C(c)<2^d$ and $\wt(h_C(c))=2t$, and $\cZ(c)\gets\emptyset$ otherwise\;
}
\Return $\Certify(\cX,\cY,\cZ,s)$\;
\end{algorithm}

The maps satisfy $h_A(a)+h_B(b)\equiv h_C(a+b)\pmod p$. We say that a pair $(a',b')\in A\times B$ is \emph{represented at} $c\in C$ in a trial if $\cX(a')=\{X\}$, $\cY(b')=\{Y\}$ and $\cZ(c)=\{Z\}$ with $X\sqcup Y=Z$. In this case $\pi(h_A(a')+h_B(b'))=\pi(h_C(c))$, so $h_A(a')+h_B(b')=h_C(c)$, and hence $a'+b'\equiv c\pmod p$, since $\xi$ is invertible modulo $p$. Moreover, if $a+b=c$ and $(h_A(a),h_B(b))$ is valid, then $h_A(a)+h_B(b)<2^d<p$ is congruent to $h_C(c)$ modulo $p$, hence equal to it, and $(a,b)$ is represented at $c$. By Claim~\ref{clm:certify}(i), every element output by a trial lies in $A+B$.

We now bound the probability that a trial outputs a fixed $c\in C\cap(A+B)$. The analysis uses only the following two properties of the affine maps.

\begin{lemma}\label{lem:affine}
Fix the prime $p$ and elements $a$, $a'$ and $b$. Then $(h_A(a),h_B(b))$ is uniform on $[p]^2$. If moreover $a'\not\equiv a\pmod p$, then for all $x,y,z\in[p]$,
\[
  \Pr\big[h_A(a)=x,\ h_B(b)=y,\ h_A(a')=z\big]\le\frac{1}{p^2(p-1)}.
\]
\end{lemma}

\begin{proof}
For each $\xi$, the maps $\alpha\mapsto h_A(a)$ and $\beta\mapsto h_B(b)$ are bijections of $[p]$, which gives the first claim. For the second claim, $h_A(a)-h_A(a')\equiv\xi(a-a')$, and $a-a'$ is invertible modulo $p$, so the three conditions determine $\xi$; then $h_A(a)=x$ determines $\alpha$ and $h_B(b)=y$ determines $\beta$. So at most one of the $(p-1)p^2$ triples $(\xi,\alpha,\beta)$ satisfies the conditions.
\end{proof}

\begin{lemma}\label{lem:binary-trial}
Suppose that $4^d\ge16c_0\,n^2\binom{2t}{t}\log U$ and $2^d\ge32c_0\,n\log U$. Then for every $c\in C\cap(A+B)$, a single trial outputs $c$ with probability at least $\binom{d}{2t}\binom{2t}{t}\big/(8\cdot4^d)$.
\end{lemma}

\begin{proof}
Fix $a\in A$ and $b\in B$ with $a+b=c$. By Claim~\ref{clm:certify}(ii), the trial outputs $c$ if the following two conditions hold.
\begin{itemize}
\item $(h_A(a),h_B(b))$ is a valid pair. As shown above, $(a,b)$ is then represented at $c$.
\item For all $(a',b')\in A\times B$ with $a'+b'\neq c$, the pair $(a',b')$ is not represented at $c$ (a false-positive pair).
\end{itemize}
Let $\cC$ be the event that the first condition holds, and let $\cB$ be the event that some false-positive pair is represented at $c$, so that the second condition is $\neg\cB$. Hence the trial outputs $c$ with probability at least $\Pr[\cC\cap\neg\cB]=\Pr[\cC]-\Pr[\cC\cap\cB]$. We show that $\Pr[\cC]\ge\binom{d}{2t}\binom{2t}{t}/(4\cdot4^d)$ and $\Pr[\cC\cap\cB]\le\binom{d}{2t}\binom{2t}{t}/(8\cdot4^d)$, which gives the lemma.

First, by \cref{lem:affine}, $(h_A(a),h_B(b))$ is uniform on $[p]^2$. Since there are $\binom{d}{2t}\binom{2t}{t}$ valid pairs and $p\le2^{d+1}$, we get $\Pr[\cC\mid p]=\binom{d}{2t}\binom{2t}{t}/p^2\ge\binom{d}{2t}\binom{2t}{t}/(4\cdot4^d)$.

Now let $(x,y)$ be a valid pair, and suppose that $h_A(a)=x$ and $h_B(b)=y$. If a false-positive pair $(a',b')$ is represented at $c$, then $a'+b'\equiv c\pmod p$, so $(a',b')$ lies in
\[
  F_p=\{(a',b')\in A\times B:\ a'+b'\neq c,\ a'+b'\equiv c\pmod p\},
\]
and $h_A(a')$ is one of the $\binom{2t}{t}$ integers whose set of ones is a $t$-subset of $\pi(x+y)$. We distinguish two cases.
\begin{itemize}
\item If $a'\not\equiv a\pmod p$, then by \cref{lem:affine} and a union bound over these integers, the probability that $h_A(a)=x$, $h_B(b)=y$ and $(a',b')$ is represented at $c$ is at most $\binom{2t}{t}/(p^2(p-1))$.
\item If $a'\equiv a\pmod p$, then also $b'\equiv b\pmod p$, so $p$ divides $a'-a\neq0$ for some $a'\in A$, or $b'-b\neq0$ for some $b'\in B$. Let $\cD$ be this event. It depends only on $p$, so the probability that $h_A(a)=x$, $h_B(b)=y$ and such a pair $(a',b')$ is represented at $c$ is at most $\mathbbm{1}_\cD/p^2$.
\end{itemize}
The event $\cC$ is the disjoint union, over the $\binom{d}{2t}\binom{2t}{t}$ valid pairs $(x,y)$, of the events that $h_A(a)=x$ and $h_B(b)=y$. Hence, by a union bound over $F_p$ and the two cases,
\begin{align*}
  \Pr[\cC\cap\cB\mid p]
  &=\sum_{(x,y)\text{ valid}}\Pr[h_A(a)=x,\ h_B(b)=y,\ \cB\mid p]\\
  &\le\sum_{(x,y)\text{ valid}}\Big(\sum_{\substack{(a',b')\in F_p\\a'\not\equiv a\ (\mathrm{mod}\ p)}}\frac{\binom{2t}{t}}{p^2(p-1)}+\frac{\mathbbm{1}_\cD}{p^2}\Big)\\
  &\le\frac{\binom{d}{2t}\binom{2t}{t}}{p^2}\Big(\frac{|F_p|\binom{2t}{t}}{p-1}+\mathbbm{1}_\cD\Big)
  \le\frac{\binom{d}{2t}\binom{2t}{t}}{4^d}\Big(\frac{|F_p|\binom{2t}{t}}{2^d}+\mathbbm{1}_\cD\Big).
\end{align*}
Finally, we average over $p$. The integers $a'+b'-c$, $a'-a$ and $b'-b$ above are nonzero and have absolute value less than $2U$. By \cref{fact:primes}, each of the at most $n^2$ pairs $(a',b')$ with $a'+b'\neq c$ lies in $F_p$ with probability at most $c_0\log U/2^d$, so $\E[|F_p|]\le c_0n^2\log U/2^d$, and similarly $\Pr[\cD]\le2c_0n\log U/2^d$. By the two assumptions,
\[
  \Pr[\cC\cap\cB]
  \le\frac{\binom{d}{2t}\binom{2t}{t}}{4^d}\Big(\frac{c_0n^2\binom{2t}{t}\log U}{4^d}+\frac{2c_0n\log U}{2^d}\Big)
  \le\frac{\binom{d}{2t}\binom{2t}{t}}{4^d}\Big(\frac1{16}+\frac1{16}\Big)
  =\frac{\binom{d}{2t}\binom{2t}{t}}{8\cdot4^d}.
\]
\end{proof}
We now analyze the running time.

\begin{lemma}\label{lem:binary-time}
If $d=\Theta(\log n)$, then a trial takes expected time
\[
  O\Big(d^2\Big(n+\binom{d}{\le s}\Big)+d^2\binom{2t}{>s}\cdot\frac{n\binom{d}{2t}}{2^d}\Big).
\]
\end{lemma}

\begin{proof}
Drawing the prime takes expected $\polylog n$ time by \cref{fact:primes}, and computing the families takes $O(nd)$ time. By Claim~\ref{clm:certify}(iii), with $m=d$ and $n_0\le2n$, the call to $\Certify$ takes $O\big(d^2(n+\binom{d}{\le s})+d^2\binom{2t}{>s}\sum_c|\cZ(c)|\big)$ time. For fixed $p$, $\xi$ and $\alpha$, the value $h_C(c)$ is uniform on $[p]$ as $\beta$ varies, so $\Pr[\cZ(c)\neq\emptyset]=\binom{d}{2t}/p\le\binom{d}{2t}/2^d$.
\end{proof}

\begin{proof}[Proof of \cref{thm:cimy}]
Let $t=\lfloor0.2\log n\rfloor$ and $s=\lceil0.367\log n\rceil$, so that $t\le s<2t$, and let
  $d=\Big\lceil\frac12\log\Big(16c_0n^2\binom{2t}{t}\log U\Big)\Big\rceil$,
so that $16c_0n^2\binom{2t}{t}\log U\le4^d<64c_0n^2\binom{2t}{t}\log U$. For large $n$ we have $\binom{2t}{t}\ge64c_0\log U$, so also $2^d\ge32c_0n\log U$, and \cref{lem:binary-trial} applies. By \cref{fact:entropy}, $\binom{2t}{t}=n^{0.4+o(1)}$, so $d=(1.2+o(1))\log n$, and in particular $2t\le d$.

By \cref{lem:binary-trial} and the choice of $\mu$, the algorithm misses a fixed $c\in C\cap(A+B)$ with probability at most $\big(1-\binom{d}{2t}\binom{2t}{t}/(8\cdot4^d)\big)^{\mu}\le e^{-1}<1/2$, and it never reports an element outside $A+B$.
Since $4^d<64c_0n^2\binom{2t}{t}\log U$, we have $\mu\le512c_0\log U\cdot n^2/\binom{d}{2t}+1$. Since $d=(1.2+o(1))\log n$ and $2t=(0.4+o(1))\log n$, \cref{fact:entropy} gives $\binom{d}{2t}=n^{1.2H(1/3)+o(1)}$, so $\mu=n^{2-1.2H(1/3)+o(1)}\le n^{0.89805}$. Similarly, since $s/d\le\frac12$, we have $\binom{d}{\le s}\le2^{dH(s/d)}=n^{1.2H(0.367/1.2)+o(1)}\le n^{1.06597}$.
Hence the first term of \cref{lem:binary-time}, multiplied by $\mu$, is at most $\mu d^2\big(n+\binom{d}{\le s}\big)\le n^{1.96403}$.

For the last term, $\mu\binom{d}{2t}/2^d\le512c_0\log U\cdot n^2/2^d+1$, since $\binom{d}{2t}\le2^d$. By \cref{fact:entropy}, $4^d\ge8c_0n^2\,4^t\log U/\sqrt t$, so $n^2/2^d\le n\,2^{-t}\,t^{1/4}=n^{0.8+o(1)}$. Moreover, since $2t-s\le t$,
\[
  \binom{2t}{>s}\le\binom{2t}{\le2t-s}\le2^{2t\,H((2t-s)/2t)}=n^{0.4H(0.033/0.4)+o(1)}\le n^{0.16438}.
\]
Hence the last term, multiplied by $\mu$, is at most $n^{1.9644}$, so the overall worst-case running time is $O(n^{1.965})$.
\end{proof}
\section{Many-to-One Representations}\label{sec:improved}
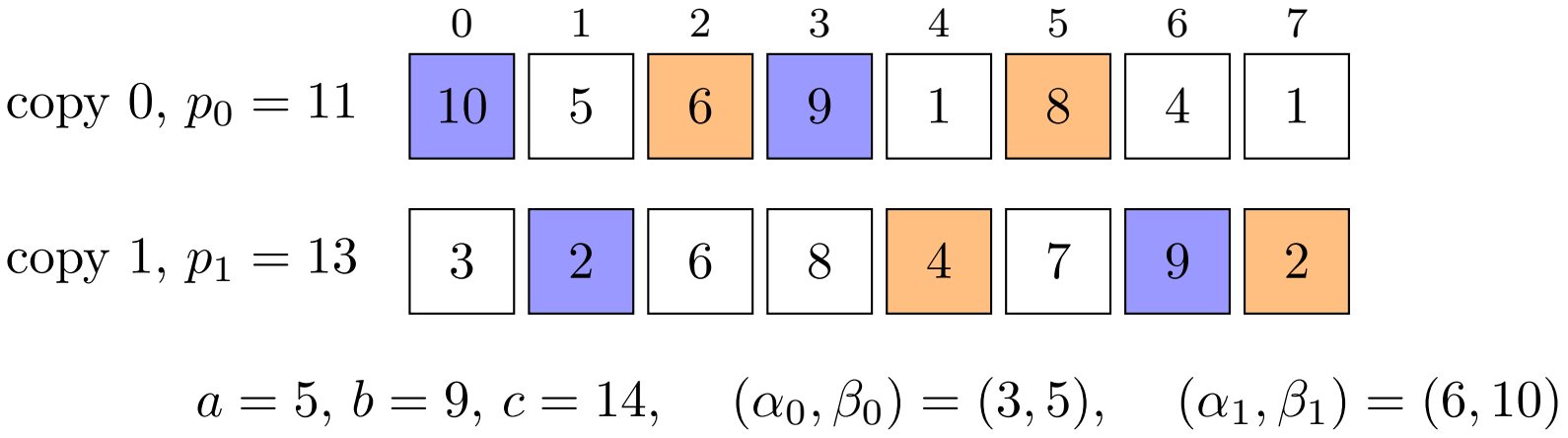
\begin{figure}[t]
\centering
\begin{tikzpicture}[
  x=8mm, y=8mm,
  every node/.style={text=black},
  cell/.style={draw=black, line width=0.4pt, minimum size=7mm, inner sep=0pt, font=\small},
  xs/.style={cell, fill=blue!40},
  ys/.style={cell, fill=orange!50},
  no/.style={cell, fill=white},
]
\def\crow#1#2{%
  \foreach \sty/\w [count=\i from 0] in {#2} {\node[\sty] at (\i,#1) {$\w$};}%
}
\foreach \i in {0,...,7} {\node[font=\scriptsize] at (\i,0.7) {$\i$};}
\node[anchor=east, font=\small] at (-0.7,0) {copy $0$, $p_0=11$};
\crow{0}{xs/10,no/5,ys/6,xs/9,no/1,ys/8,no/4,no/1}
\node[anchor=east, font=\small] at (-0.7,-1.3) {copy $1$, $p_1=13$};
\crow{-1.3}{no/3,xs/2,no/6,no/8,ys/4,no/7,xs/9,ys/2}
\node[anchor=north, font=\small, align=center] at (3.5,-2.1)
  {$a=5$, $b=9$, $c=14$, \quad $(\alpha_0,\beta_0)=(3,5)$, \quad $(\alpha_1,\beta_1)=(6,10)$};
\end{tikzpicture}
\caption{An example of the representation of \cref{sec:improved}, with $L=8$ and $t=2$. Each row is one copy of $[L]$, and each cell shows the weight of its element. With the values below the rows, the targets are $a+\alpha_0=8$ and $b+\beta_0\equiv3\pmod{11}$ in copy~$0$, and $a+\alpha_1=11$ and $b+\beta_1\equiv6\pmod{13}$ in copy~$1$. Hence $\cX(a)$ consists of the $4$ sets $(x_0,x_1)$ with $x_0=\{0,3\}$ and $x_1\in\{\{0,3\},\{1,6\},\{4,5\},\{6,7\}\}$, and $\cY(b)$ consists of the $6$ sets $(y_0,y_1)$ with $y_0\in\{\{0,6\},\{1,3\},\{2,5\}\}$ and $y_1\in\{\{1,4\},\{4,7\}\}$. The blue and orange cells show one example of sets $X\in\cX(a)$ and $Y\in\cY(b)$, respectively. Since $X\cap Y=\emptyset$, $(a,X,b,Y)$ is a representation at $Z=X\sqcup Y$, and $Z\in\cZ(c)$ for $c=a+b$.}
\label{fig:example}
\end{figure}

In this section we prove \cref{thm:main}. The algorithm follows \cref{sec:cimy}, but it replaces the binary representation with random weights in $\Z_p$. Here, every number is mapped to a family of sets, whereas in \cref{sec:cimy} it is mapped to at most one set. The elements of the ground set are assigned random weights, and a number is mapped to all $t$-sets whose weight is its residue after a random shift. We use two independent copies of this representation, each with its own prime (see \Cref{fig:example}).

Let $L$ and $t$ be positive integers with $2t\le L$. A \emph{valid pair} is now an ordered pair $(x,y)$ of disjoint sets in $\binom{[L]}{t}$, and its union is the set $x\cup y\in\binom{[L]}{2t}$. Every set in $\binom{[L]}{2t}$ is the union of exactly $\binom{2t}{t}$ valid pairs, so the number of valid pairs is $K=\binom{L}{2t}\binom{2t}{t}$. Every set in $\binom{[L]}{t}$ is the first entry of exactly $\binom{L-t}{t}$ valid pairs. In particular, $K=\binom{L}{t}\binom{L-t}{t}\le\binom{L}{t}^2$.

For a prime $p$ and a vector $\bl=(\lambda_0,\dots,\lambda_{L-1})\in\Z_p^L$, the \emph{weight} of a set $x\subseteq[L]$ is $\bl(x)=\sum_{i\in x}\lambda_i\bmod p$. If $x\cap y=\emptyset$, then $\bl(x\cup y)=\bl(x)+\bl(y)$. 

The following lemma shows that if there are at least $p^2$ valid pairs, then a uniformly random pair of residues is the pair of weights of some valid pair with constant probability.

\begin{lemma}\label{lem:cover}
Let $p>2$ be a prime with $p^2\le\binom{L}{2t}\binom{2t}{t}$ and $p\le\frac14\binom{L}{2t}$. Let $\bl\in\Z_p^L$ and $(u,v)\in\Z_p^2$ be uniform and independent, and let $W$ be the number of valid pairs $(x,y)$ with $\bl(x)=u$ and $\bl(y)=v$. Then $\Pr[W\ge1]\ge4/17$.
\end{lemma}

\begin{proof}
Since $W$ is a nonnegative integer random variable, the second moment method gives $\Pr[W\ge1]\ge\E[W]^2/\E[W^2]$. Hence it suffices to show that $\E[W^2]\le\frac{17}{4}\E[W]^2$.

We say that a valid pair $(x,y)$ is counted if $\bl(x)=u$ and $\bl(y)=v$, so that $W$ is the number of counted valid pairs. Since $(u,v)$ is uniform and independent of $\bl$, every valid pair is counted with probability $p^{-2}$. Hence $\E[W]=K/p^2$, and $\E[W]\ge1$ since $p^2\le K$. Writing $W$ as a sum of indicators, $\E[W^2]$ is the sum, over all ordered pairs of valid pairs, of the probability that both are counted.

Consider two valid pairs $(x,y)$ and $(x',y')$. Both are counted if and only if $(u,v)=(\bl(x),\bl(y))$, $\bl(x')=\bl(x)$ and $\bl(y')=\bl(y)$. For every $\bl$, the first condition holds with probability $p^{-2}$ over $(u,v)$. The other two conditions say that $\bl\cdot\mathbf d\equiv0$ and $\bl\cdot\mathbf d'\equiv0\pmod p$, where $\mathbf d=\mathbf 1_x-\mathbf 1_{x'}$ and $\mathbf d'=\mathbf 1_y-\mathbf 1_{y'}$ are vectors in $\{-1,0,1\}^L$. The map $\bl\mapsto(\bl\cdot\mathbf d,\bl\cdot\mathbf d')$ is linear, so it maps the uniform $\bl$ to a uniform element of its image. The image is a subspace of $\Z_p^2$ of dimension $r$, the rank of $\{\mathbf d,\mathbf d'\}$ over $\Z_p$ ($r\in\{0,1,2\}$), so it has $p^r$ elements. Hence both valid pairs are counted with probability $p^{-2-r}$, and we call $r$ the rank of the two valid pairs.

Two valid pairs of rank one are correlated, and we first bound how many there are. Fix a valid pair $(x,y)$, and let $(x',y')$ be a valid pair such that the two have rank one. If $\mathbf d=\mathbf 0$ or $\mathbf d'=\mathbf 0$, then $x'=x$ or $y'=y$, which allows at most $2\binom{L-t}{t}$ valid pairs. Otherwise, $\mathbf d'=\pm\mathbf d$. If $\mathbf d'=\mathbf d$, then $\mathbf 1_x-\mathbf 1_y=\mathbf 1_{x'}-\mathbf 1_{y'}$ and since $x\cap y=x'\cap y'=\emptyset$, it holds that $x=x'$, contradicting $\mathbf d\neq\mathbf 0$. If $\mathbf d'=-\mathbf d$, then $\mathbf 1_x+\mathbf 1_y=\mathbf 1_{x'}+\mathbf 1_{y'}$, so $(x',y')$ is one of the $\binom{2t}{t}$ valid pairs with the same union as $(x,y)$. Hence each valid pair has rank one with at most $\nu=2\binom{L-t}{t}+\binom{2t}{t}$ valid pairs.

We now sum over the ordered pairs of valid pairs, grouped by their rank $r\in\{0,1,2\}$.
\begin{itemize}
\item Two valid pairs of rank $0$ are equal. They contribute $Kp^{-2}=\E[W]$.
\item Valid pairs of rank $1$ contribute at most $K\nu p^{-3}=\E[W]^2\cdot\nu p/K$. Since $K=\binom{L}{t}\binom{L-t}{t}$, $p\le\sqrt K\le\binom{L}{t}$ and $p\le\frac14\binom{L}{2t}$, we have $\nu p/K=2p/\binom{L}{t}+p/\binom{L}{2t}\le\frac94$.
\item There are at most $K^2$ ordered pairs of valid pairs of rank $2$, and they contribute at most $K^2p^{-4}=\E[W]^2$.
\end{itemize}
Altogether, $\E[W^2]\le\E[W]+\frac{9}{4}\E[W]^2+\E[W]^2\le\frac{17}{4}\E[W]^2$.
\end{proof}

\paragraph{The algorithm.}

Let $L$, $t$, $s$ and $P$ be integers with $4t\le L$, $2t\le s<4t$ and $P\ge2$, to be fixed later. The ground set is $[2L]$, which we view as two copies of $[L]$. We identify a set $X\subseteq[2L]$ with the pair $(x_0,x_1)$ of its parts in the two copies, where $x_0=X\cap[L]$ and $x_1=\{i-L:\ i\in X\setminus[L]\}$, and we write $\binom{[L]}{t}^2$ for the family of sets $X$ with $|x_0|=|x_1|=t$. For $X,Y\in\binom{[L]}{t}^2$ and $Z\in\binom{[L]}{2t}^2$, we have $X\sqcup Y=Z$ if and only if, for both $j\in\{0,1\}$, the pair $(x_j,y_j)$ is a valid pair with union $z_j$.

The algorithm runs $O(1)$ independent trials of \cref{alg:weighted-trial}, and reports that $c\in A+B$ for every $c\in C$ that is output by some trial.

\begin{algorithm}[H]
\caption{$\textsc{WeightedTrial}(A,B,C)$}\label{alg:weighted-trial}
\For{$j\in\{0,1\}$}{
  draw a uniformly random prime $p_j\in(P,2P]$, uniform $\alpha_j,\beta_j\in\Z_{p_j}$ and a uniform $\bl_j\in\Z_{p_j}^L$\;
  group the sets in $\binom{[L]}{t}$ and in $\binom{[L]}{2t}$ by their weight under $\bl_j$\;
}
\For{$a\in A$}{
  $\cX(a)\gets\{X\in\binom{[L]}{t}^2:\ \bl_j(x_j)\equiv a+\alpha_j\pmod{p_j}\text{ for }j=0,1\}$\;
}
\For{$b\in B$}{
  $\cY(b)\gets\{Y\in\binom{[L]}{t}^2:\ \bl_j(y_j)\equiv b+\beta_j\pmod{p_j}\text{ for }j=0,1\}$\;
}
\For{$c\in C$}{
  $\cZ(c)\gets\{Z\in\binom{[L]}{2t}^2:\ \bl_j(z_j)\equiv c+\alpha_j+\beta_j\pmod{p_j}\text{ for }j=0,1\}$\;
}
\Return $\Certify(\cX,\cY,\cZ,s)$\;
\end{algorithm}

The sets in $\cX(a)$ and $\cY(b)$ have size $2t$ and those in $\cZ(c)$ have size $4t$, so $\Certify$ is applied with $m=2L$ and with $2t$ in place of $t$. By Claim~\ref{clm:certify}(i), every element output by a trial lies in $A+B$. If $X\in\cX(a)$, $Y\in\cY(b)$ and $X\cap Y=\emptyset$, then $Z=X\sqcup Y$ satisfies $\bl_j(z_j)=\bl_j(x_j)+\bl_j(y_j)\equiv a+b+\alpha_j+\beta_j\pmod{p_j}$ for both $j$, so $Z\in\cZ(a+b)$. \Cref{fig:example} shows the families $\cX(a)$ and $\cY(b)$ in a small example, together with one such set $Z$.

\begin{lemma}\label{lem:weighted-time}
If $L=\Theta(\log n)$, then a trial takes expected time
\[
  O\bigg(L^2\Big(n+\binom{2L}{\le s}\Big)+L^2\binom{4t}{>s}\cdot\frac{n\binom{L}{2t}^2}{P^2}+P\bigg).
\]
\end{lemma}

\begin{proof}
Drawing the primes takes expected $\polylog P$ time by \cref{fact:primes}. Computing the weights of all sets in $\binom{[L]}{t}$ and $\binom{[L]}{2t}$, and grouping them by weight in arrays of size $p_j$, takes $O\big(L(\binom{L}{t}+\binom{L}{2t})+P\big)$ time. Each family $\cX(a)$ is the product of two groups, one for each copy, and similarly for $\cY(b)$ and $\cZ(c)$, so all families can be listed in $O(n)$ time plus their total size. Given the primes and the weights, $a+\alpha_j$ is uniform modulo $p_j$, independently for $j=0,1$, so $\E[|\cX(a)|]=\prod_j\binom{L}{t}/p_j\le\binom{L}{t}^2/P^2$. Similarly, $\E[|\cY(b)|]\le\binom{L}{t}^2/P^2$ and $\E[|\cZ(c)|]\le\binom{L}{2t}^2/P^2$. The lemma then follows from Claim~\ref{clm:certify}(iii), with $m=2L$ and with $2t$ in place of $t$.
\end{proof}

\paragraph{Completeness.}
Fix $c\in C\cap(A+B)$, and $a\in A$ and $b\in B$ with $a+b=c$. Recall the constant $c_0$ from Fact~\ref{fact:primes} and let $\varepsilon>0$. We show that a trial outputs $c$ with constant probability, provided that the parameters satisfy the following conditions.
\begin{enumerate}[label=(\alph*)]
\item\label{cond:cover} Every prime $p\in(P,2P]$ satisfies $p^2\le\binom{L}{2t}\binom{2t}{t}$ and $p\le\frac14\binom{L}{2t}$, and moreover $\binom{L}{2t}\binom{2t}{t}\le8P^2$.
\item\label{cond:many} $\binom{L}{2t}\ge2^{11}c_0\,n\log U$.
\item\label{cond:prime} $P\ge n^{1/2+\varepsilon}$.
\end{enumerate}

As in \cref{sec:cimy}, a pair $(a',b')\in A\times B$ is \emph{represented at} $Z$ if $(a',X',b',Y')$ is a representation at $Z$ for some $X'$ and $Y'$, and it is a \emph{false-positive pair} if $a'+b'\neq c$. If $(a,b)$ is represented at $Z$, then $Z\in\cZ(c)$. By Claim~\ref{clm:certify}(ii), the trial outputs $c$ whenever $(a,b)$ is represented at some set at which no false-positive pair is represented. Let $\cC$ be the event that $(a,b)$ is represented at some set. We first show that $\cC$ holds with constant probability, and then that false-positive pairs are rarely represented at the same set as $(a,b)$.

\begin{lemma}\label{lem:candidate}
Under condition~\ref{cond:cover}, $\Pr[\cC]\ge1/25$.
\end{lemma}

\begin{proof}
The event $\cC$ holds if and only if, for both $j\in\{0,1\}$, some valid pair $(x_j,y_j)$ satisfies $\bl_j(x_j)\equiv a+\alpha_j$ and $\bl_j(y_j)\equiv b+\beta_j\pmod{p_j}$. Fix the primes. For each $j$, the weights $\bl_j$ and the pair $(a+\alpha_j,b+\beta_j)$ are uniform and independent, so by condition~\ref{cond:cover}, \cref{lem:cover} applies to copy $j$ and gives the required valid pair with probability at least $4/17$. Since the two copies are independent, both valid pairs exist with probability at least $(4/17)^2>1/25$.
\end{proof}

Let $N$ be the number of pairs of representations $(a,X,b,Y)$ and $(a',X',b',Y')$ at the same set with $a'+b'\neq c$. Since $a$ and $b$ are fixed, such a pair is determined by $X,Y,a',X',b',Y'$. The trial outputs $c$ if $\cC$ holds and $N=0$, so it outputs $c$ with probability at least $\Pr[\cC\cap N=0]\ge\Pr[\cC]-\Pr[N\ge1]$.

Let $\kappa=\binom{2t}{t}/P$. For $(a',b')\in A\times B$ and $j\in\{0,1\}$, let $d_j(a',b')$ be $1$ if $a'+b'\equiv c\pmod{p_j}$ and $0$ otherwise, and let $e_j(a',b')$ be $1$ if $a'\equiv a$ and $b'\equiv b\pmod{p_j}$ and $0$ otherwise. For a false-positive pair, $d_j=1$ means that the pair passes the test $a'+b'\equiv c$ modulo $p_j$, like the pairs in $F_p$ in the proof of \cref{lem:binary-trial}, and $e_j=1$ means that copy $j$ cannot separate it from $(a,b)$, as in the case $a'\equiv a$ there.

\begin{lemma}\label{lem:spoiler}
Assume that $\binom{L}{2t}\binom{2t}{t}\le8P^2$, and fix the primes $p_0$ and $p_1$. Then
\[
  \E[N\mid p_0,p_1]\le64\sum_{(a',b'):\ a'+b'\neq c}\big(\kappa^2d_0d_1+\kappa\,d_0e_1+\kappa\,e_0d_1+e_0e_1\big),
\]
where $d_j$ and $e_j$ are evaluated at $(a',b')$.
\end{lemma}

\begin{proof}
Fix $(a',b')$ with $a'+b'\neq c$, and sets $X,Y,X',Y'$ such that, for both $j$, the pairs $(x_j,y_j)$ and $(x'_j,y'_j)$ are valid pairs with the same union. Then $(a,X,b,Y)$ and $(a',X',b',Y')$ are representations at the same set if and only if $X\in\cX(a)$, $Y\in\cY(b)$, $X'\in\cX(a')$ and $Y'\in\cY(b')$. Since $\bl_j(x'_j)+\bl_j(y'_j)\equiv\bl_j(x_j)+\bl_j(y_j)\pmod{p_j}$, this holds if and only if, for both $j$,
\[
  \bl_j(x_j)\equiv a+\alpha_j,\qquad
  \bl_j(y_j)\equiv b+\beta_j,\qquad
  \bl_j(x'_j)-\bl_j(x_j)\equiv a'-a,\qquad
  a'+b'\equiv c\pmod{p_j}.
\]
For every choice of the weights, the shifts satisfy the first two conditions with probability $p_j^{-2}$, and the two copies are independent.
If $x'_j\neq x_j$, then $\bl_j(x'_j)-\bl_j(x_j)$ is uniform in $\Z_{p_j}$, so the remaining conditions of copy $j$ hold with probability $d_j/p_j<d_j/P$. If $x'_j=x_j$, they hold if and only if $a'\equiv a$ and $a'+b'\equiv c\pmod{p_j}$, that is, if and only if $e_j=1$.

There are $K^2$ choices of $(X,Y)$. Given $(X,Y)$, for each $j$ there are fewer than $\binom{2t}{t}$ choices of $(x'_j,y'_j)$ with $x'_j\neq x_j$, and one with $x'_j=x_j$. Summing over the choices of $X,Y,X',Y'$, the pair $(a',b')$ contributes at most
\[
  \frac{K^2}{(p_0p_1)^2}\prod_j\Big(\binom{2t}{t}\frac{d_j}{P}+e_j\Big)
  \le64\prod_j\big(\kappa d_j+e_j\big)
  =64\big(\kappa^2d_0d_1+\kappa\,d_0e_1+\kappa\,e_0d_1+e_0e_1\big),
\]
since $K/p_j^2\le K/P^2\le8$ for both $j$.
\end{proof}

\begin{lemma}\label{lem:weighted-trial}
Under conditions \ref{cond:cover}--\ref{cond:prime}, for large $n$, a single trial outputs $c$ with probability at least $1/40$.
\end{lemma}

\begin{proof}
By \cref{lem:candidate}, it suffices to show that $\Pr[N\ge1]\le3/200$. Recall that every nonzero integer of absolute value less than $2U$ is divisible by $p_j$ with probability at most $\eta=c_0\log U/P$, independently for $j=0,1$. By conditions~\ref{cond:cover} and~\ref{cond:many},
\[
  \kappa\eta=\frac{c_0\binom{2t}{t}\log U}{P^2}\le\frac{8c_0\log U}{\binom{L}{2t}}\le\frac{2^{-8}}{n}.
\]
Given the primes, Markov's inequality gives $\Pr[N\ge1\mid p_0,p_1]\le\min(1,\E[N\mid p_0,p_1])$. We bound $\E[N\mid p_0,p_1]$ by \cref{lem:spoiler}. Writing $\sum$ for the sum over pairs $(a',b')$ with $a'+b'\neq c$, this gives
\begin{align*}
  \Pr[N\ge1]\le{}&
  \E\Big[64\kappa^2\sum d_0d_1\Big]
  +\E\Big[\min\Big(1,64\kappa\sum d_0e_1\Big)\Big]\\
  &+\E\Big[\min\Big(1,64\kappa\sum e_0d_1\Big)\Big]
  +\E\Big[\min\Big(1,64\sum e_0e_1\Big)\Big].
\end{align*}
We bound the four terms separately.
\begin{itemize}
\item First term. For a pair with $a'+b'\neq c$, the integer $a'+b'-c$ is nonzero and has absolute value less than $2U$, so $d_j=1$ with probability at most $\eta$, independently for $j=0,1$. Hence each of the at most $n^2$ pairs has $d_0d_1=1$ with probability at most $\eta^2$. Since $\kappa$ does not depend on the primes, this term is at most $64\kappa^2n^2\eta^2=64(\kappa\eta)^2n^2$, which is at most $64\cdot2^{-16}=2^{-10}$ by the bound on $\kappa\eta$.
\item Second term. Let $A_1=\{a'\in A:\ a'\equiv a\pmod{p_1}\}$ and $B_1=\{b'\in B:\ b'\equiv b\pmod{p_1}\}$. A pair has $e_1=1$ if and only if it lies in $A_1\times B_1$, and $p_0$ is independent of $p_1$, so averaging over $p_0$ gives $\E\big[\sum d_0e_1\bigm| p_1\big]\le\eta\,|A_1|\,|B_1|$. Since $\min(1,\cdot)$ is concave, Jensen's inequality gives
\[
  \E\Big[\min\Big(1,64\kappa\sum d_0e_1\Big)\Big]\le\E\big[\min\big(1,64\kappa\eta\,|A_1|\,|B_1|\big)\big].
\]
We now use $\min(1,u)\le\sqrt u$ for $u\ge0$, and then $\sqrt{xy}\le(x+y)/2$ for $x,y\ge0$:
\[
  \E\big[\min\big(1,64\kappa\eta\,|A_1|\,|B_1|\big)\big]
  \le8\sqrt{\kappa\eta}\;\E\Big[\sqrt{|A_1|\,|B_1|}\Big]
  \le4\sqrt{\kappa\eta}\;\E\big[|A_1|+|B_1|\big].
\]
Each $a'\neq a$ satisfies $p_1\mid a'-a$ with probability at most $\eta$, so $\E|A_1|\le1+n\eta$, and similarly $\E|B_1|\le1+n\eta$. Hence this term is at most $8\sqrt{\kappa\eta}\,(1+n\eta)\le(1+n\eta)/(2\sqrt n)$.
\item Third term. This is symmetric to the second term, with the roles of $p_0$ and $p_1$ exchanged.
\item Fourth term. It is nonzero only if some pair with $a'+b'\neq c$ is congruent to $(a,b)$ modulo both primes. Such a pair has $a'\neq a$ and $p_0,p_1\mid a'-a$, or $b'\neq b$ and $p_0,p_1\mid b'-b$, so this term is at most $2n\eta^2$.
\end{itemize}
By condition~\ref{cond:prime}, $n\eta\le c_0n^{1/2-\varepsilon}\log U$, so for large $n$ we have $(1+n\eta)/(2\sqrt n)\le2^{-10}$ and $2n\eta^2\le2^{-10}$. Altogether, $\Pr[N\ge1]\le 3/200$.
\end{proof}

We now choose the parameters and prove \cref{thm:main}.

\begin{proof}[Proof of \cref{thm:main}]
Let $\rho=0.14271$ and $\theta=0.13384$. We use the values
\[
  H(\rho)\approx0.59129,\qquad H(\rho/2)\approx0.37096,\qquad H(\theta)\approx0.56788,\qquad H(\theta/\rho)\approx0.33594.
\]
Let $L$ be the least integer such that $t=\lfloor\rho L/2\rfloor$ satisfies $\binom{L}{2t}\ge2^{11}c_0\,n\log U$. Increasing $L$ by one multiplies $\binom{L}{2\lfloor\rho L/2\rfloor}$ by at most a constant factor, so $\binom{L}{2t}=n^{1+o(1)}$. Together with \cref{fact:entropy}, this gives $L=(1+o(1))\log n/H(\rho)$, as well as $\binom{2t}{t}=n^{\rho/H(\rho)+o(1)}$ and $\binom{L}{t}=n^{H(\rho/2)/H(\rho)+o(1)}$. Let
\[
  P=\bigg\lfloor\frac12\sqrt{\binom{L}{2t}\binom{2t}{t}}\bigg\rfloor
  \qquad\text{and}\qquad
  s=\lfloor2\theta L\rfloor.
\]
We check conditions \ref{cond:cover}--\ref{cond:prime}, for large $n$. Every prime $p\le2P$ satisfies $p^2\le\binom{L}{2t}\binom{2t}{t}$, and $p\le\sqrt{\binom{L}{2t}\binom{2t}{t}}\le\frac14\binom{L}{2t}$ because $\binom{2t}{t}\le n^{0.24136}\le\frac1{16}\binom{L}{2t}$. Moreover, $\binom{L}{2t}\binom{2t}{t}\le8P^2$. This is condition~\ref{cond:cover}, and condition~\ref{cond:many} holds by the choice of $L$. Since $P=n^{(1+\rho/H(\rho))/2+o(1)}\ge n^{0.62}$, condition~\ref{cond:prime} holds with $\varepsilon=0.1$. Finally, $4t\le L$ and $2t\le s<4t$, because $\rho<\frac14$ and $\rho/2<\theta<\rho$.

By \cref{lem:weighted-trial}, a trial outputs each $c\in C\cap(A+B)$ with probability at least $1/40$, so $40$ trials miss it with probability at most $(39/40)^{40}<1/2$, and the algorithm never reports an element outside $A+B$. By the amplification argument of \cref{sec:prelim}, it remains to show that a trial takes expected time $O(n^{1.92081})$. Since $L=\Theta(\log n)$, we may bound the terms of \cref{lem:weighted-time}.
\begin{itemize}
\item Since $s\le2\theta L$ and $\theta\le\frac12$, we have $L^2\big(n+\binom{2L}{\le s}\big)\le L^2\big(n+2^{2LH(\theta)}\big)=n^{2H(\theta)/H(\rho)+o(1)}\le n^{1.92080}$.
\item Since $P^2\ge\binom{L}{2t}\binom{2t}{t}/8$, the expected number of queried sets satisfies $n\binom{L}{2t}^2/P^2\le8n\binom{L}{2t}/\binom{2t}{t}=n^{2-\rho/H(\rho)+o(1)}$. Since $4t-s\le2t$ and $s/4t$ tends to $\theta/\rho$, we have $\binom{4t}{>s}\le\binom{4t}{\le4t-s}\le2^{4t\,H(s/4t)}=n^{2\rho H(\theta/\rho)/H(\rho)+o(1)}$. So the second term is at most $n^{2-\rho/H(\rho)+2\rho H(\theta/\rho)/H(\rho)+o(1)}\le n^{1.92081}$.
\end{itemize}
Hence the worst-case running time is $O(n^{1.921})$.
\end{proof}

\section*{AI Disclosure}
This paper is the result of joint work between the author and Claude Opus 5.5 (Anthropic). 
The main theorem is based on the idea that the set representation of Chan et al.\ can be improved, and we believe that it can be improved further.
Moreover, the author's main contribution is to make the results accessible: to organize the algorithm and its analysis, and to present them clearly. The author takes full responsibility for the content of this paper, including the correctness of all proofs and the accuracy of all citations.

\bibliographystyle{alphaurl}
\bibliography{bibliography}

\end{document}